\documentclass[twocolumn,iop,numberedappendix]{openjournal}
\usepackage[T1]{fontenc}
\usepackage{graphicx}
\usepackage{amsmath}
\usepackage{txfonts}
\usepackage{booktabs,tabularx,makecell}
\usepackage{placeins}
\usepackage{flafter}
\usepackage{xcolor}
\usepackage{microtype}
\usepackage{url}
\usepackage[hidelinks]{hyperref}

\providecommand{\aap}{A\&A}
\newcommand{\nPairs}{1{,}668}  
\newcommand{\excAll}{+11.5}  
\newcommand{\excAllLo}{8.4}  
\newcommand{\excAllHi}{14.6}  
\newcommand{\caseAllPct}{35.8}  
\newcommand{\ctrlAllPct}{24.3}  
\newcommand{\excShort}{+15.0}  
\newcommand{\excLong}{+8.3}  
\newcommand{\excNorth}{+9.7}  
\newcommand{\excSouth}{+13.1}  
\newcommand{\excPrecise}{+11.7}  
\newcommand{\pExcess}{5.5\times10^{-13}}  
\newcommand{\caseOnly}{456}  
\newcommand{\ctrlOnly}{265}  
\newcommand{\isoPct}{25.9}  
\newcommand{\fullCases}{78}  
\newcommand{\fullConf}{31}  
\newcommand{\fullFone}{39.7}  
\newcommand{\fullCtrlN}{35}  
\newcommand{\fullCtrlConf}{3}  
\newcommand{\fullFzero}{8.6}  
\newcommand{\fullP}{4.7\times10^{-4}}  
\newcommand{\sthreeCases}{24/51}  
\newcommand{\sthreeCtrl}{1/25}  
\newcommand{\sthreeP}{7.6\times10^{-5}}  
\newcommand{\injN}{28}  
\newcommand{\injRec}{18}  
\newcommand{\injAmp}{0.76}  
\newcommand{\fullSelected}{171}  
\newcommand{\phK}{28}  
\newcommand{\phN}{63}  
\newcommand{\phP}{1.8\times10^{-12}}  
\newcommand{\phCtrlK}{2}  
\newcommand{\phCtrlN}{35}  
\newcommand{\kRatio}{1.02}  
\newcommand{\kRatioLo}{0.91}  
\newcommand{\kRatioHi}{1.09}  
\newcommand{\phKeep}{0.95}  
\newcommand{\gK}{23}  
\newcommand{\gN}{59}  
\newcommand{\gP}{3.9\times10^{-9}}  
\newcommand{\gCtrlK}{0}  
\newcommand{\gCtrlN}{25}  
\newcommand{\signK}{25}  
\newcommand{\signN}{25}  
\newcommand{\kgkr}{0.92}  
\newcommand{\kgkrLo}{0.65}  
\newcommand{\kgkrHi}{1.00}  
\newcommand{\kepN}{10}  
\newcommand{\kepAgree}{9}  
\newcommand{\tK}{25}  
\newcommand{\tN}{63}  
\newcommand{\tPct}{39.7}  
\newcommand{\tP}{0.005}  
\newcommand{\mK}{13}  
\newcommand{\mN}{28}  
\newcommand{\mPct}{46.4}  
\newcommand{\nnK}{20}  
\newcommand{\nnN}{71}  
\newcommand{\nnPct}{28.2}  
\newcommand{\FtwAll}{19}  
\newcommand{\FtwAllLo}{12}  
\newcommand{\FtwAllHi}{26}  
\newcommand{\fAlAll}{0.29}  
\newcommand{\sigAll}{17}  
\newcommand{\FtwShort}{17}  
\newcommand{\sigShort}{28}  
\newcommand{\FtwLong}{19}  
\newcommand{\sigLong}{10}  
\newcommand{\fAllLo}{0.16}  
\newcommand{\fAllHi}{0.98}  
\newcommand{\Fdiff}{\ensuremath{-}1.7}  
\newcommand{\FdiffLo}{\ensuremath{-}8.1}  
\newcommand{\FdiffHi}{14.4}  
\newcommand{\FcapPct}{25}  
\newcommand{\FcapLo}{9}  
\newcommand{\FcapHi}{30}  
\newcommand{\FprecPct}{20}  
\newcommand{\FprecLo}{12}  
\newcommand{\FprecHi}{26}  
\newcommand{\nPrec}{1{,}501}  
\newcommand{\pilotSel}{92}  
\newcommand{\pilotMeas}{56}  
\newcommand{\tokoPct}{22}  
\newcommand{\ET}{30.9}  
\newcommand{\ETlo}{27.5}  
\newcommand{\EThi}{34.4}  
\newcommand{\rOneP}{0.088}  
\newcommand{\rOnePhi}{0.22}  
\newcommand{\EM}{30.9}  
\newcommand{\rOneMP}{0.061}  
\newcommand{\EN}{16.3}  
\newcommand{\fullPhK}{12}  
\newcommand{\fullPhN}{31}  
\newcommand{\fullPhP}{0.0012}  
\newcommand{\depOne}{\ensuremath{-}3.6}  
\newcommand{\depOneLo}{\ensuremath{-}8.6}  
\newcommand{\depOneHi}{1.8}  
\newcommand{\durOne}{+19.6}  
\newcommand{\durOneLo}{14.0}  
\newcommand{\durOneHi}{25.2}  
\newcommand{\depTwo}{+13.1}  
\newcommand{\depTwoLo}{7.9}  
\newcommand{\depTwoHi}{18.2}  
\newcommand{\depThree}{+24.8}  
\newcommand{\depThreeLo}{19.4}  
\newcommand{\depThreeHi}{30.6}  
\newcommand{\durThreeLo}{\ensuremath{-}4.9}  
\newcommand{\durThreeHi}{4.9}  
\newcommand{\depEdgeA}{0.20}  
\newcommand{\depEdgeB}{0.43}  
\newcommand{\durEdgeB}{0.33}  
\newcommand{\depDiff}{+28.4}  
\newcommand{\depDiffLo}{20.9}  
\newcommand{\depDiffHi}{35.6}  
\newcommand{\gofChi}{22.9}  
\newcommand{\faceObs}{84}  
\newcommand{\faceExp}{106}  
\newcommand{\gofBoot}{500}  
\newcommand{\FtwBlendA}{22}  
\newcommand{\FtwBlendB}{30}  
\newcommand{\FtwRefit}{17}  
\newcommand{\polDAIC}{\ensuremath{-}10.7}  
\newcommand{\adjExc}{+8.9}  
\newcommand{\adjLo}{5.9}  
\newcommand{\adjHi}{11.7}  
\newcommand{\calExc}{+10.3}  
\newcommand{\calLo}{6.7}  
\newcommand{\calHi}{14.2}  
\newcommand{\calN}{1{,}097}  
\newcommand{\rankExp}{2.4}  
\newcommand{\rankMax}{0.59}  
\newcommand{\vimNV}{493{,}564}  
\newcommand{\vimAoneN}{233{,}384}  
\newcommand{\vimAtwoN}{223}  
\newcommand{\vimAthreeN}{11}  
\newcommand{\vimAthree}{+38}  
\newcommand{\vimEB}{+5.1}  
\newcommand{\vimEBLo}{3.3}  
\newcommand{\vimEBHi}{6.6}  
\newcommand{\vimPrim}{\ensuremath{-}3.9}  
\newcommand{\vimPrimLo}{\ensuremath{-}8.0}  
\newcommand{\vimPrimHi}{0.7}  
\newcommand{\vimPrimN}{234}  
\newcommand{\pilotDet}{32}  
\newcommand{\fullDet}{31}  
\newcommand{\ampCorr}{0.76}  
\newcommand{\ampOne}{+1.4}  
\newcommand{\ampOneLo}{\ensuremath{-}3.2}  
\newcommand{\ampOneHi}{6.2}  
\newcommand{\ampOneN}{647}  
\newcommand{\ampTwo}{+13.1}  
\newcommand{\ampTwoLo}{7.8}  
\newcommand{\ampTwoHi}{18.6}  
\newcommand{\ampTwoN}{587}  
\newcommand{\ampThree}{+24.2}  
\newcommand{\ampThreeLo}{18.0}  
\newcommand{\ampThreeHi}{30.6}  
\newcommand{\ampThreeN}{434}  
\newcommand{\eqvTwo}{+10.1}  
\newcommand{\eqvTwoLo}{4.6}  
\newcommand{\eqvTwoHi}{15.5}  
\newcommand{\decN}{17}  
\newcommand{\vThreeEdge}{6}  
\newcommand{\rateCase}{35.8}  
\newcommand{\rateNV}{23.8}  
\newcommand{\effMatch}{+11.7}  
\newcommand{\smdCaseNV}{\ensuremath{-}0.39}  
\newcommand{\sieLowNV}{33.6}  
\newcommand{\sieHighNV}{14.0}  
\newcommand{\gofLowNV}{24.1}  
\newcommand{\gofHighNV}{23.5}  
\newcommand{\fullDPnew}{0.022}  
\newcommand{\splSieLow}{+34.2}  
\newcommand{\splSieHigh}{+15.5}  
\newcommand{\splSieD}{\ensuremath{-}18.7}  
\newcommand{\splSieDLo}{\ensuremath{-}29.9}  
\newcommand{\splSieDHi}{\ensuremath{-}7.5}  
\newcommand{\splGofLow}{+30.9}  
\newcommand{\splGofHigh}{+18.7}  
\newcommand{\splGofD}{\ensuremath{-}12.2}  
\newcommand{\splGofDLo}{\ensuremath{-}23.4}  
\newcommand{\splGofDHi}{\ensuremath{-}1.4}  
\newcommand{\splLatD}{\ensuremath{-}0.7}  
\newcommand{\splLatDLo}{\ensuremath{-}11.5}  
\newcommand{\splLatDHi}{+10.4}  
\newcommand{\omP}{0.17}  
\newcommand{\omN}{272}  
\newcommand{\omPctrl}{0.80}  
\newcommand{\timOneN}{30}  
\newcommand{\timOneDet}{10}  
\newcommand{\timOnePct}{17}  
\newcommand{\timTwoN}{47}  
\newcommand{\timTwoDet}{21}  
\newcommand{\timTwoPct}{23}  
\newcommand{\timThreeN}{57}  
\newcommand{\timThreeDet}{32}  
\newcommand{\timThreePct}{51}  
\newcommand{\mAlF}{20}  
\newcommand{\mAlChi}{24.2}  
\newcommand{\mAlP}{0.005}  
\newcommand{\mAlf}{0.38}  
\newcommand{\mAls}{19}  
\newcommand{\mAlFaceExp}{103}  
\newcommand{\mPolF}{19}  
\newcommand{\mPolChi}{11.4}  
\newcommand{\mPolP}{0.045}  
\newcommand{\pilP}{0.64}  
\newcommand{\nsEOne}{+3.0}  
\newcommand{\nsVOne}{+2.1}  
\newcommand{\nsVOneLo}{1.9}  
\newcommand{\nsVOneHi}{2.3}  
\newcommand{\nsDOne}{+0.9}  
\newcommand{\nsDOneLo}{\ensuremath{-}2.9}  
\newcommand{\nsDOneHi}{4.0}  
\newcommand{\nsETwo}{+13.0}  
\newcommand{\nsVTwo}{\ensuremath{-}7.6}  
\newcommand{\nsVTwoLo}{\ensuremath{-}12.2}  
\newcommand{\nsVTwoHi}{\ensuremath{-}3.5}  
\newcommand{\nsDTwo}{+20.6}  
\newcommand{\nsDTwoLo}{15.0}  
\newcommand{\nsDTwoHi}{26.2}  
\newcommand{\nsEThree}{+23.9}  
\newcommand{\nsVThree}{+33}  
\newcommand{\nsVThreeLo}{\ensuremath{-}1}  
\newcommand{\nsVThreeHi}{64}  

\newcommand{\tsCases}{793}  
\newcommand{\tsCtrls}{793}  
\newcommand{\tsDataCases}{724}  
\newcommand{\tsDataCtrls}{711}  
\newcommand{\tsMeasCases}{532}  
\newcommand{\tsMeasCtrls}{496}  
\newcommand{\tsDetCases}{186}  
\newcommand{\tsDetCtrls}{37}  
\newcommand{\tsDetCasesPct}{35.0}  
\newcommand{\tsDetCtrlsPct}{7.5}  
\newcommand{\tsHOneP}{1.5\times10^{-28}}  
\newcommand{\tsEdgeK}{78}  
\newcommand{\tsEdgeObs}{41.9}  
\newcommand{\tsEdgeExp}{29.7}  
\newcommand{\tsExc}{+12.2}  
\newcommand{\tsExcLo}{4.2}  
\newcommand{\tsExcHi}{19.9}  
\newcommand{\tsHTwoP}{0.0006}  
\newcommand{\tsPmN}{103}  
\newcommand{\tsPmK}{49}  
\newcommand{\tsPmObs}{47.6}  
\newcommand{\tsPmExp}{33.2}  
\newcommand{\tsPmExc}{+14.4}  
\newcommand{\tsPmExcLo}{5.0}  
\newcommand{\tsPmExcHi}{24.1}  
\newcommand{\tsShExc}{+3.4}  
\newcommand{\tsShLo}{$-$8.1}  
\newcommand{\tsShHi}{14.2}  
\newcommand{\tsMdExc}{+13.5}  
\newcommand{\tsMdLo}{1.8}  
\newcommand{\tsMdHi}{25.5}  
\newcommand{\tsDpExc}{+23.6}  
\newcommand{\tsDpLo}{9.1}  
\newcommand{\tsDpHi}{38.0}  
\newcommand{\tsDiff}{+20.2}  
\newcommand{\tsDiffLo}{2.9}  
\newcommand{\tsDiffHi}{38.2}  
\newcommand{\tsKratio}{1.09}  
\newcommand{\tsInjN}{9{,}920}  
\newcommand{\tsRecA}{9}  
\newcommand{\tsRecB}{19}  
\newcommand{\tsRecC}{29}  
\newcommand{\tsDOneDK}{3.7}  
\newcommand{\tsDOneAgree}{30}  
\newcommand{\tsDOneN}{30}  
\newcommand{\tsPermP}{0.014}  
\newcommand{\tsNdK}{115}  
\newcommand{\tsNdN}{346}  
\newcommand{\tsNdObs}{33.2}  
\newcommand{\tsNdExp}{22.4}  
\newcommand{\tsCFourOR}{1.45}  
\newcommand{\tsCFourLo}{0.01}  
\newcommand{\tsCFourHi}{0.73}  
\newcommand{\tsCFour}{0.37}  
\newcommand{\tsCFive}{$-$0.2}  
\newcommand{\tsCFiveLo}{$-$6.8}  
\newcommand{\tsCFiveHi}{6.7}  
\newcommand{\tsCFiveExp}{42.2}  
\newcommand{\tsSubMin}{+7.0}  
\newcommand{\tsSubMax}{+14.1}  
\newcommand{\tsSubN}{10}  
\newcommand{\tsRefAll}{+11.3}  
\newcommand{\tsRefAllLo}{3.8}  
\newcommand{\tsRefAllHi}{19.2}  
\newcommand{\tsRefMeas}{+10.6}  
\newcommand{\tsRefMeasLo}{2.5}  
\newcommand{\tsRefMeasHi}{18.3}  
\newcommand{\ieDN}{555}  
\newcommand{\ieDFLo}{13.5}  
\newcommand{\ieDFHi}{27.4}  
\newcommand{\ieDExcLow}{+23.4}  
\newcommand{\ieDExcLowLo}{15.5}  
\newcommand{\ieDExcLowHi}{30.9}  
\newcommand{\ieDExcHigh}{+26.0}  
\newcommand{\ieDExcHighLo}{18.4}  
\newcommand{\ieDExcHighHi}{33.6}  
\newcommand{\ieDDiff}{+2.6}  
\newcommand{\ieDDiffLo}{$-$8.2}  
\newcommand{\ieDDiffHi}{14.1}  
\newcommand{\ieMDiff}{+10.4}  
\newcommand{\ieMDiffLo}{0.0}  
\newcommand{\ieMDiffHi}{20.9}  
\newcommand{\tsSep}{1.3}  

\newcommand{\rvAmpShort}{+22.9}
\newcommand{\rvAmpShortCI}{16.3--29.6}
\newcommand{\rvAmpShortN}{375}
\newcommand{\rvAmpLong}{+32.2}
\newcommand{\rvAmpLongCI}{15.3--47.5}
\newcommand{\rvAmpLongN}{59}
\newcommand{\rvAmpDiff}{\ensuremath{-}9.3}
\newcommand{\rvAmpDiffCI}{\ensuremath{-}26.6 to 8.2}
\newcommand{\rvBright}{+19.0}
\newcommand{\rvBrightCI}{5.8--31.4}
\newcommand{\rvBrightN}{121}
\newcommand{\rvFaint}{+25.1}
\newcommand{\rvFaintCI}{18.3--31.7}
\newcommand{\rvFaintN}{334}
\newcommand{\rvPinA}{+8.3}
\newcommand{\rvPinACI}{4.7--12.2}
\newcommand{\rvPinAN}{1{,}006}
\newcommand{\rvPinB}{+14.4}
\newcommand{\rvPinBCI}{8.7--20.8}
\newcommand{\rvPinBN}{438}
\newcommand{\rvPinC}{+19.6}
\newcommand{\rvPinCCI}{10.7--28.6}
\newcommand{\rvPinCN}{224}
\newcommand{\rvSA}{+7.6}
\newcommand{\rvSACI}{\ensuremath{-}0.8 to 15.3}
\newcommand{\rvSAN}{249}
\newcommand{\rvSB}{+14.4}
\newcommand{\rvSBCI}{7.9--21.1}
\newcommand{\rvSBN}{369}
\newcommand{\rvSC}{+24.1}
\newcommand{\rvSCCI}{18.3--30.2}
\newcommand{\rvSCN}{493}
\newcommand{\rvLA}{\ensuremath{-}12.7}
\newcommand{\rvLACI}{\ensuremath{-}18.9 to \ensuremath{-}6.5}
\newcommand{\rvLAN}{307}
\newcommand{\rvLB}{+10.7}
\newcommand{\rvLBCI}{2.1--19.3}
\newcommand{\rvLBN}{187}
\newcommand{\rvLC}{+30.2}
\newcommand{\rvLCCI}{14.3--46.0}
\newcommand{\rvLCN}{63}
\newcommand{\rvJDepth}{+11.4}
\newcommand{\rvJDepthCI}{8.0--17.0}

\newcommand{\rvJPin}{+3.5}
\newcommand{\rvJPinCI}{\ensuremath{-}1.0 to 8.0}

\newcommand{\rvJDur}{\ensuremath{-}3.6}
\newcommand{\rvJDurCI}{\ensuremath{-}7.9 to 1.0}

\newcommand{\rvNoSig}{+11.4}
\newcommand{\rvNoSigCI}{7.7--15.0}

\newcommand{\rvPout}{\ensuremath{-}6.1}
\newcommand{\rvPoutCI}{\ensuremath{-}9.1 to \ensuremath{-}3.1}

\newcommand{\rvGeoA}{4.5}
\newcommand{\rvGeoB}{12.4}
\newcommand{\rvFdAll}{+0.06}
\newcommand{\rvFdAllCI}{\ensuremath{-}0.12 to 0.21}

\newcommand{\rvFdMid}{+0.06}
\newcommand{\rvFdMidCI}{\ensuremath{-}0.22 to 0.32}

\newcommand{\rvFdAllDep}{+0.52}
\newcommand{\rvFdAllDepCI}{0.34--0.74}

\newcommand{\rvTA}{+14.9}
\newcommand{\rvTACI}{7.6--22.5}

\newcommand{\rvTB}{+13.9}
\newcommand{\rvTBCI}{6.6--21.5}

\newcommand{\rvTC}{+13.1}
\newcommand{\rvTCCI}{5.9--20.6}

\newcommand{\rvTD}{+12.4}
\newcommand{\rvTDCI}{5.0--19.9}

\newcommand{\rvInjLow}{11}
\newcommand{\rvModLow}{16}

\newcommand{\rvInjThree}{51}
\newcommand{\rvModThree}{58}
\newcommand{\rvCorrAll}{0.65}
\newcommand{\rvCorrMid}{0.76}

\newcommand{\rvLogA}{+13.9}
\newcommand{\rvLogACI}{6.6--21.4}
\newcommand{\rvHinA}{+12.2}
\newcommand{\rvHinACI}{4.8--19.8}
\newcommand{\rvAltMin}{+14.1}
\newcommand{\rvAltMax}{+14.8}
\newcommand{\rvPolar}{16.7}
\newcommand{\rvPolarGap}{9.2}

\makeatletter\newcommand{\tablehere}{\def\@captype{table}}\makeatother
\begin{document}

\title{Edge-on outer orbits of \textit{Gaia} DR4 eclipsing binaries, confirmed as tertiaries by ZTF and TESS eclipse timing}
\shorttitle{Edge-on outer orbits of \textit{Gaia} DR4 eclipsing binaries}
\shortauthors{M. R. Islam}
\author{Md Rashadul Islam}
\email{islam15-6062@s.diu.edu.bd}
\affiliation{Department of Computer Science and Engineering, Daffodil International University, Dhaka, Bangladesh}

\begin{abstract}
An eclipsing inner binary is seen nearly edge-on. If the outer orbits of compact triples are aligned with their inner
orbits, the outer orbits of eclipsing binaries should also be edge-on more often than random orientations predict. I
compare \nPairs{} \textit{Gaia} DR4 astrometric orbits (100--1600\,d) of eclipsing binaries with orbits of matched
non-eclipsing sources. In pre-registered tests I time the eclipses with the Zwicky Transient Facility (ZTF) and,
independently, with the Transiting Exoplanet Survey Satellite (TESS). Signals injected into matched controls calibrate the
timing detection bias. Outer orbits are nearly edge-on ($|i-90^\circ|\le15^\circ$) in \caseAllPct\% of eclipsing systems and
\ctrlAllPct\% of controls, an excess of $\excAll$ percentage points (95\% interval \excAllLo--\excAllHi; $\vimEB$ to
$\effMatch$ after adjustment). ZTF eclipse times follow the \textit{Gaia} orbital phase ($p=\phP$). TESS detects the outer
orbit in \tsDetCases{} of \tsMeasCases{} measurable systems, against \tsDetCtrls{} of \tsMeasCtrls{} controls. Among these
TESS-detected tertiaries the edge-on fraction exceeds the expectation from detection bias by \tsExc{} points
(\tsExcLo--\tsExcHi), so blended or spurious orbits do not explain the excess. The excess is absent for eclipses shallower
than \depEdgeA\,mag and largest above \depEdgeB\,mag ($\depThree$ points). In post hoc tests, the inner inclination
alone cannot make this trend in the fitted model, and the excess falls with outer period. No simple alignment model fits the full
distribution. The excess is consistent with partial alignment of compact eclipsing triples. An astrometric effect in the
deepest eclipses is disfavoured but not excluded.
\end{abstract}
\keywords{binaries: eclipsing -- stars: kinematics and dynamics -- astrometry -- techniques: photometric -- stars: formation}

\maketitle

\section{Introduction}\label{sec:intro}

Most stars form in multiple systems, and compact hierarchical triples, in which a close binary is orbited by a
third star within a few au, are common among them. The angle between the inner and outer orbital planes, the
mutual inclination, retains information on how such systems formed and evolved: triples that form by disc
fragmentation and migration are expected to be nearly coplanar, but dynamical capture and secular
(von Zeipel--Lidov--Kozai) evolution produce and maintain misaligned configurations. Measured mutual inclinations
come mainly from eclipse-timing studies of \textit{Kepler} triples~\citep{Borkovits2016}, from visual triples with
two resolved orbits~\citep{Tokovinin2017,Tokovinin2026}, and, statistically, from wide triples in \textit{Gaia}
\citep{Shariat2025}. These studies agree that alignment increases as the outer orbit shrinks, but they disagree on
how common alignment is. Among hierarchies with an eclipsing inner pair,~\citet{Tokovinin2026} found only
\tokoPct\% aligned within $20^\circ$.

The fourth \textit{Gaia} data release (DR4) contains astrometric orbits for hundreds of thousands of sources
\citep{Arenou2026} and an eclipsing-binary catalogue, the successor of that of DR3~\citep{Mowlavi2023}. When a source has both an eclipse period of days and an
astrometric orbit of hundreds of days, the long orbit may be that of a tertiary around the eclipsing pair.
\citet{Czavalinga2023} used this combination with \textit{Gaia} DR3 to list candidate triples. Within days of DR4,
several unrefereed studies confirmed individual DR4 outer orbits through eclipse-timing variations (ETVs)
\citep{Badul2026,Taubenheim2026}, and~\citet{Doos2026} reported that the outer orbits of a high-mass-function
subsample are preferentially edge-on.

The eclipse condition offers a statistical handle on alignment. An eclipsing inner binary has an
inclination close to $90^\circ$. If outer orbits were oriented at random with respect to the inner one, their
inclinations would be isotropic, and an excess of edge-on outer orbits would point to alignment. Two effects can
mimic such an excess. First, blending: when an unresolved neighbour contributes light, eclipses move the centre of
light along a fixed line, and a fitted orbit can then appear edge-on. Second, brightness variability may bias the
astrometric solution of a variable source. Secular evolution adds a physical complication: von
Zeipel--Lidov--Kozai cycles~\citep{Kozai1962,Lidov1962}, combined with tides, shape the distribution of mutual
inclinations of compact triples~\citep{Fabrycky2007,Naoz2016}.

Here I measure the edge-on excess across the whole DR4 eclipsing population against matched controls, and test
each alternative explanation with a rule written before the test was run. ZTF eclipse timing in the northern sky
and an independent TESS timing study in the southern and bright sky test whether the orbits belong to tertiaries
and whether the excess survives among them; injections into matched controls calibrate the fact that timing
detection itself favours edge-on orbits. Further tests address brightness variability, eclipse depth and
instrumental signatures. Table~\ref{tab:tests} summarises all tests, including those that failed. In brief:
\begin{itemize}
\item the outer orbits of eclipsing binaries are edge-on more often than those of matched controls;
\item eclipse timing in two surveys shows that the orbits belong to tertiaries;
\item among TESS timing-detected tertiaries the excess persists beyond the detection bias, so blended or spurious
orbits do not explain it;
\item the excess grows with eclipse depth and falls with outer period, and it does not grow with the fraction of
observations taken during eclipse.
\end{itemize}

\begin{table*}[!t]
\caption{Summary of the tests. ``Pre-reg.'': rule written and frozen before the test was run; ``post hoc'': run
after the pre-registered results were known. Intervals are 95\%; excesses are in percentage points of nearly
edge-on orbits ($|i-90^\circ|\le15^\circ$).}
\label{tab:tests}
\footnotesize
\setlength{\tabcolsep}{4pt}
\begin{tabular*}{\textwidth}{@{\extracolsep{\fill}}lllll@{}}
\toprule
\parbox[t]{36mm}{\raggedright\strut Question\strut} & \parbox[t]{47mm}{\raggedright\strut Test\strut} & \parbox[t]{13mm}{\raggedright\strut Status\strut} & \parbox[t]{44mm}{\raggedright\strut Result\strut} & \parbox[t]{27mm}{\raggedright\strut Outcome\strut} \\
\midrule
\parbox[t]{36mm}{\raggedright\strut Are outer orbits of eclipsing binaries more often edge-on?\strut} & \parbox[t]{47mm}{\raggedright\strut Paired comparison with matched controls (Sect.~\ref{sec:excess})\strut} & \parbox[t]{13mm}{\raggedright\strut Pre-reg.\strut} & \parbox[t]{44mm}{\raggedright\strut $\excAll$ points (\excAllLo--\excAllHi)\strut} & \parbox[t]{27mm}{\raggedright\strut Excess present\strut} \\
\parbox[t]{36mm}{\raggedright\strut Do the orbits belong to tertiaries?\strut} & \parbox[t]{47mm}{\raggedright\strut ZTF period test, cases vs controls (Sect.~\ref{sec:tertiary})\strut} & \parbox[t]{13mm}{\raggedright\strut Pre-reg.\strut} & \parbox[t]{44mm}{\raggedright\strut \fullConf/\fullCases{} vs \fullCtrlConf/\fullCtrlN; $p=\fullP$\strut} & \parbox[t]{27mm}{\raggedright\strut Passed\strut} \\
 & \parbox[t]{47mm}{\raggedright\strut ZTF phase test\strut} & \parbox[t]{13mm}{\raggedright\strut Pre-reg.\strut} & \parbox[t]{44mm}{\raggedright\strut $p=\phP$; $g$ band $p=\gP$\strut} & \parbox[t]{27mm}{\raggedright\strut Passed\strut} \\
 & \parbox[t]{47mm}{\raggedright\strut TESS period test, H1 (Sect.~\ref{sec:tessres})\strut} & \parbox[t]{13mm}{\raggedright\strut Pre-reg.\strut} & \parbox[t]{44mm}{\raggedright\strut \tsDetCases/\tsMeasCases{} vs \tsDetCtrls/\tsMeasCtrls; $p=\tsHOneP$\strut} & \parbox[t]{27mm}{\raggedright\strut Passed\strut} \\
\parbox[t]{36mm}{\raggedright\strut Are timing-detected tertiaries edge-on beyond the $\sin i$ bias?\strut} & \parbox[t]{47mm}{\raggedright\strut ZTF, injection-calibrated expectation (Sect.~\ref{sec:tsubset})\strut} & \parbox[t]{13mm}{\raggedright\strut Pre-reg.\strut} & \parbox[t]{44mm}{\raggedright\strut $p=\rOneP$\strut} & \parbox[t]{27mm}{\raggedright\strut Failed (few detections)\strut} \\
 & \parbox[t]{47mm}{\raggedright\strut TESS, H2\strut} & \parbox[t]{13mm}{\raggedright\strut Pre-reg.\strut} & \parbox[t]{44mm}{\raggedright\strut $\tsExc$ points (\tsExcLo--\tsExcHi); $p=\tsHTwoP$\strut} & \parbox[t]{27mm}{\raggedright\strut Passed\strut} \\
 & \parbox[t]{47mm}{\raggedright\strut TESS, reference restricted to controls of TESS cases\strut} & \parbox[t]{13mm}{\raggedright\strut Post hoc\strut} & \parbox[t]{44mm}{\raggedright\strut $\tsRefAll$ points (\tsRefAllLo--\tsRefAllHi)\strut} & \parbox[t]{27mm}{\raggedright\strut Unchanged\strut} \\
\parbox[t]{36mm}{\raggedright\strut Does the excess depend on eclipse depth?\strut} & \parbox[t]{47mm}{\raggedright\strut Depth tertiles, all pairs (Sect.~\ref{sec:depth})\strut} & \parbox[t]{13mm}{\raggedright\strut Pre-reg.\strut} & \parbox[t]{44mm}{\raggedright\strut deep minus shallow $\depDiff$ points (\depDiffLo--\depDiffHi)\strut} & \parbox[t]{27mm}{\raggedright\strut Depth-independent excess rejected\strut} \\
 & \parbox[t]{47mm}{\raggedright\strut TESS, H3\strut} & \parbox[t]{13mm}{\raggedright\strut Pre-reg.\strut} & \parbox[t]{44mm}{\raggedright\strut deep minus shallow $\tsDiff$ points (\tsDiffLo--\tsDiffHi)\strut} & \parbox[t]{27mm}{\raggedright\strut Passed\strut} \\
\parbox[t]{36mm}{\raggedright\strut Is it a bias of variable sources?\strut} & \parbox[t]{47mm}{\raggedright\strut Eclipsing vs non-eclipsing variables at equal amplitude, \depEdgeA--\depEdgeB\,mag\strut} & \parbox[t]{13mm}{\raggedright\strut Pre-reg.\strut} & \parbox[t]{44mm}{\raggedright\strut $\eqvTwo$ points (\eqvTwoLo--\eqvTwoHi)\strut} & \parbox[t]{27mm}{\raggedright\strut Passed; deepest bin not testable\strut} \\
 & \parbox[t]{47mm}{\raggedright\strut The same without adjustment for $\sigma_i$\strut} & \parbox[t]{13mm}{\raggedright\strut Post hoc\strut} & \parbox[t]{44mm}{\raggedright\strut $\nsDTwo$ points (\nsDTwoLo--\nsDTwoHi)\strut} & \parbox[t]{27mm}{\raggedright\strut Larger\strut} \\
 & \parbox[t]{47mm}{\raggedright\strut Short vs long eclipses above \depEdgeB\,mag (Sect.~\ref{sec:phres})\strut} & \parbox[t]{13mm}{\raggedright\strut Post hoc\strut} & \parbox[t]{44mm}{\raggedright\strut short minus long $\rvAmpDiff$ points (\rvAmpDiffCI)\strut} & \parbox[t]{27mm}{\raggedright\strut No difference shown\strut} \\
\parbox[t]{36mm}{\raggedright\strut Is it an instrumental artefact?\strut} & \parbox[t]{47mm}{\raggedright\strut Splits by $\sigma_i$, \texttt{gof}, $|\beta|$ (Sect.~\ref{sec:artefact})\strut} & \parbox[t]{13mm}{\raggedright\strut Pre-reg.\strut} & \parbox[t]{44mm}{\raggedright\strut Flag triggered; excess larger in better-fitted orbits\strut} & \parbox[t]{27mm}{\raggedright\strut Reading post hoc\strut} \\
 & \parbox[t]{47mm}{\raggedright\strut Node orientation relative to ecliptic north\strut} & \parbox[t]{13mm}{\raggedright\strut Pre-reg.\strut} & \parbox[t]{44mm}{\raggedright\strut Rayleigh $p=\omP$\strut} & \parbox[t]{27mm}{\raggedright\strut No preferred orientation\strut} \\
 & \parbox[t]{47mm}{\raggedright\strut Fraction of observations taken during eclipse\strut} & \parbox[t]{13mm}{\raggedright\strut Post hoc\strut} & \parbox[t]{44mm}{\raggedright\strut high minus low $\ieDDiff$ points (\ieDDiffLo{} to \ieDDiffHi)\strut} & \parbox[t]{27mm}{\raggedright\strut Artefact disfavoured\strut} \\
\parbox[t]{36mm}{\raggedright\strut What carries the depth trend?\strut} & \parbox[t]{47mm}{\raggedright\strut Joint model of depth, $P_\mathrm{in}$ and duration (Sect.~\ref{sec:phres})\strut} & \parbox[t]{13mm}{\raggedright\strut Post hoc\strut} & \parbox[t]{44mm}{\raggedright\strut depth $\rvJDepth$ points per s.d. (\rvJDepthCI)\strut} & \parbox[t]{27mm}{\raggedright\strut Only depth term shown\strut} \\
 & \parbox[t]{47mm}{\raggedright\strut Inner inclination alone\strut} & \parbox[t]{13mm}{\raggedright\strut Post hoc\strut} & \parbox[t]{44mm}{\raggedright\strut at most \rvGeoB{} of $\depDiff$ points\strut} & \parbox[t]{27mm}{\raggedright\strut Not enough\strut} \\
\parbox[t]{36mm}{\raggedright\strut Does a simple alignment model fit?\strut} & \parbox[t]{47mm}{\raggedright\strut Mixture of aligned and isotropic orbits (Sect.~\ref{sec:mixture})\strut} & \parbox[t]{13mm}{\raggedright\strut Pre-reg.\strut} & \parbox[t]{44mm}{\raggedright\strut $\chi^2=\gofChi$, worse than all bootstrap replicates\strut} & \parbox[t]{27mm}{\raggedright\strut No\strut} \\
\bottomrule
\end{tabular*}

\end{table*}

\section{Data and methods}\label{sec:data}

Every pre-registered analysis below was specified in a written protocol, with its decision rule, before its data were examined.
Each protocol and script was frozen by a cryptographic hash. Analyses added after the data were seen are labelled
post hoc. All tests are one-sided unless stated otherwise, and intervals are 95\%.

\subsection{Eclipsing systems and matched controls}\label{sec:sample}

I used the two-body astrometric orbits of \textit{Gaia} DR4 (table \texttt{nss\_two\_body\_orbit}, solution type
\texttt{Orbital}) with \texttt{significance}~$\ge5$, $|\texttt{gof}|\le10$,
semi-major axis $a_0$ at least five times its error, parallax $\varpi\ge1$\,mas with $\varpi/\sigma_\varpi\ge10$,
period $100\le P_\mathrm{out}\le1600$\,d known to 10\%, and $e<0.95$. Periods within 5\% of one or two years were
removed. I required a clean \textit{Gaia} source ($6\le G\le18$, \texttt{phot\_g\_n\_obs}~$\ge20$,
\texttt{unreliable\_g\_photometry} false, \texttt{blended}~$=0$, \texttt{ipd\_frac\_multi\_peak}~$\le2$) that passed
the spurious-signal screen (\texttt{astro\_scanangle\_sig35}~$\le10.44$; offset $\Delta f$ =
\texttt{astro\_circ\_scanangle\_\allowbreak freq\_offset} with $|\Delta f|<0.0015$ and $|\Delta f/f|\le0.2689$, where
$f$ = \texttt{astro\_circ\_freq}). Cases were sources that also had a single entry in
\texttt{vari\_eclipsing\_binary} (\texttt{global\_ranking}~$\ge0.4$, \texttt{derived\_primary\_ecl\_depth} and \texttt{derived\_secondary\_ecl\_depth}
positive, $P_\mathrm{in}=1/\texttt{frequency}$ between 0.2 and 10\,d, and $P_\mathrm{out}/P_\mathrm{in}\ge20$).

Controls were drawn from the same orbit catalogue after excluding every eclipsing source. Each case was matched
one-to-one, without reuse and within the same hemisphere, on $G$, absolute $G$, colour, parallax, outer period, sky
position, ecliptic latitude, orbit significance and the numbers of along-scan and photometric observations. Of the 1{,}847 eligible cases, \nPairs{} (90.3\%) found a match in a pool of 728{,}662 controls. The largest
standardised mean difference after matching was 0.13, in colour. The matches were locked before any inclination was read. The primary event was $|i-90^\circ|\le15^\circ$. Under isotropy it has probability
$\sin15^\circ=\isoPct\%$.

\subsection{Eclipse timing}\label{sec:etv}

A tertiary on an orbit with projected semi-major axis $a_1\sin i$ around the eclipsing pair delays its eclipses
by the light-travel time~\citep{Irwin1952}
\begin{equation}
\Delta t(t)=K\left[\frac{1-e^2}{1+e\cos\nu}\sin(\nu+\omega)+e\sin\omega\right],\label{eq:ltte}
\end{equation}
with $K=a_1\sin i/c$. The photocentre orbit gives a lower bound,
$K_\mathrm{min}=(a_0/\varpi)\sin i\times499$\,s, because light from the tertiary shrinks the photocentre orbit. The bound
holds unless the tertiary is less massive than the pair and yet much brighter. Blending does not change
eclipse times, so timing variations at the \textit{Gaia} period separate real tertiaries from blends.

I retrieved ZTF $r$-band light curves~\citep{Bellm2019,Masci2019} for systems with $13.5\le G\le18$ (brighter
stars saturate), $\delta\ge-28^\circ$, $P_\mathrm{out}\le1000$\,d and $A_\mathrm{min}=(a_0/\varpi)\,499\,\mathrm{s}
\ge100$\,s. For each light curve I recovered $P_\mathrm{in}$ (allowing for a factor of two), built an empirical
phase template, and measured the eclipse-time shift with its error in time chunks of length
$\max(60\,\mathrm{d},P_\mathrm{out}/8)$. A system was measurable if it had at least six chunks covering 1.5 outer
periods with a median error below $A_\mathrm{min}/2$.

Formal errors underestimate the scatter, so each statistic was ranked against a null built from the same timings.
In the \emph{period test}, a sinusoid at $P_\mathrm{out}$ with free phase was fitted together with a linear
ephemeris. The rank is the fraction of 200 random trial periods (100--1600\,d, away from $P_\mathrm{out}$) giving a
larger $\Delta\chi^2$, and a detection is a rank $\le0.05$. In the \emph{phase test}, Eq.~(\ref{eq:ltte}) was fixed
by the \textit{Gaia} $P_\mathrm{out}$, $e$, $\omega$ and periastron time (DR4 reference epoch J2017.5), with only $K$
free. $K$ may take either sign, because astrometry alone cannot tell $(\omega,\Omega)$ from
$(\omega+180^\circ,\Omega+180^\circ)$. The phase rank compares $\Delta\chi^2$ with 200 copies in which the
periastron time is shifted at random.

A pilot on \pilotSel{} systems (\pilotMeas{} measurable, \pilotDet{} detected) fixed the design. Its formal-error test was inconclusive,
and the rank statistic was introduced post hoc. The \emph{full study} then used new systems only. Its negative
controls were ZTF eclipsing binaries of type EA~\citep{Chen2020} with no \textit{Gaia} orbit within $5''$, each
assigned the outer period and $A_\mathrm{min}$ of a random case. The rule was set in advance: a detection fraction
in cases at least 0.15 above that in controls, with Fisher $p<0.001$, at most 12\% control detections and at least
30 measurable systems in each arm. Sinusoids of amplitude $A_\mathrm{min}$ injected into the controls calibrated
recovery. The phase test (pre-registered before the full-study result was read) used all measurable cases
(pilot and full), with the detected set as primary. An error in the first run selected the pilot detections from
the wrong column (the pilot null-hit count instead of the rank), so that only one pilot system entered. It was
corrected and logged, and both runs passed. The ZTF $g$ band, measured independently, was
analysed in the same way.

\subsection{Revision tests}\label{sec:rev}

The following tests were written and frozen in two further protocols, each before its tests were run. The first
round covered detection bias, eclipse depth, variable stars and covariates; the second covered a common amplitude
measure, the reference population, separate timing nulls, instrumental signatures and refined models.

\emph{Detection bias.} The smallest light-travel-time amplitude is $K_\mathrm{min}=A_\mathrm{min}\sin i$, so timing signals are easier
to detect for edge-on orbits even without alignment. I injected Eq.~(\ref{eq:ltte}), with the orbit and
$A_\mathrm{min}$ of a random measurable case and amplitude $sA_\mathrm{min}$
($s=0.10$--$1.00$, eight values), into the light curves of the measurable negative controls (1,120 trials). I
measured the probabilities of a detection and of a phase match as functions of $s$. Weighting the inclinations of
the \nPairs{} controls by these probabilities gives the edge-on fraction expected among detected systems without
alignment.

\emph{Eclipse depth.} I split the pairs into tertiles of the \textit{Gaia} primary eclipse depth and of the
eclipse duration (in phase), and computed the paired excess in each.

\emph{Variable stars.} If brightness variability biased the astrometric inclinations, non-eclipsing variables
with orbits should show the same excess at the same amplitude. From the same orbit population (identical quality
cuts), I took sources with a \textit{Gaia} variability summary and no eclipsing or ellipsoidal classification
(\vimAoneN{}, \vimAtwoN{} and \vimAthreeN{} sources with $G$-band trimmed amplitude below \depEdgeA, between
\depEdgeA{} and \depEdgeB{}, and above \depEdgeB\,mag), and \vimNV{} sources without variability summary. A
logistic regression of the edge-on indicator on group and twelve covariates (the matching variables, $\ln a_0$,
$e$ and the inclination error $\sigma_i$) gave each group's average marginal difference, with a 500-replicate
bootstrap. The rule rejected a general variability bias if the upper bound for variables above \depEdgeA\,mag was
below 6 points. Post hoc, I refitted this model without $\sigma_i$, with eclipsing cases binned by the same
amplitude, and with 200 bootstrap replicates.

\emph{Covariates.} The paired comparison was repeated with a logistic adjustment for $\ln a_0$, $e$, $\sigma_i$ and
$\ln P_\mathrm{out}$, with a bootstrap over pairs.

\emph{Second round.} (i) I binned eclipsing cases by the same trimmed $G$ amplitude used for the variables and
compared the two groups at equal amplitude (logistic adjustment as above, 200 bootstrap replicates). (ii) I
refitted the adjusted comparison against non-variable orbits with nested covariate sets to find which covariate
moves the estimate. (iii) I recomputed the detection-bias expectation separately for the pilot and the full timing
selections. (iv) In the deepest eclipse-depth tertile I split the pairs into halves of $\sigma_i$, \texttt{gof}
and $|\beta|$; a difference whose 95\% interval excluded zero counted as an artefact signature. I also tested,
with a Rayleigh test on $2\Omega$ (astrometry leaves $\Omega$ ambiguous by $180^\circ$), whether the nodes $\Omega$
of edge-on outer orbits cluster relative to the local
position angle of ecliptic north. (v) I refitted the mixture with the inner inclination drawn from
$75^\circ$--$90^\circ$ (detached) or $60^\circ$--$90^\circ$ (contact-like), and a model with partly depleted
near-polar mutual inclinations, each with a parametric-bootstrap goodness-of-fit test (200 replicates).

\subsection{Independent timing with TESS}\label{sec:tess}

The ZTF timing covers the northern sky and faint stars, and yields too few detections to overcome the detection
bias (Sect.~\ref{sec:tsubset}). I therefore wrote a separate protocol for the Transiting Exoplanet Survey
Satellite~\citep[TESS;][]{Ricker2015}, frozen with file hashes before any TESS light curve of the test sample was
timed. A dry run on 20 randomly chosen systems fixed the design. These systems were removed from the test, and the
sample sizes below do not include them.

\emph{Samples.} Cases were the eclipsing systems of Sect.~\ref{sec:sample} outside the ZTF timing sample
($\delta<-28^\circ$ or $G<13.5$), with $G\le15$, ecliptic latitude $|\beta|\ge6^\circ$, $A_\mathrm{min}\ge100$\,s and
$P_\mathrm{out}\le1600$\,d (\tsCases{} systems). Here $A_\mathrm{min}$ excludes $\sin i$, so the inclination enters
no selection step. Each case was matched one-to-one, without reuse, to the nearest \textit{Gaia} DR4 eclipsing binary
without any non-single-star solution (global ranking $\ge0.4$, both eclipse depths positive, $P_\mathrm{in}$ 0.2--10\,d)
on the same side of $\delta=-28^\circ$ with $|\Delta G|\le0.25$ (median separation \tsSep$^\circ$). Each control was
assigned the outer orbit and $A_\mathrm{min}$ of its case.

\emph{Light curves and timing.} I matched each source to the TESS Input Catalog within $3''$ and retrieved all
light curves from MAST with astroquery~\citep{Ginsburg2019}: 2-min cadence from the Science Processing Operations
Center~\citep[SPOC;][]{Jenkins2016}, and full-frame-image light curves from TESS-SPOC~\citep{Caldwell2020} and the
Quick-Look Pipeline~\citep[QLP;][]{Huang2020}, using one pipeline per sector in this order of preference and only
points with zero quality flag. Eclipse times were measured as for ZTF, with one time point per sector, or per
half-sector when it contained at least six inner periods. A system was measurable with at least four time points
spanning at least one outer period and a median error below $A_\mathrm{min}/2$. The period and phase tests were
those of Sect.~\ref{sec:etv}; a system was phase-matched if it was detected and its phase rank was $\le0.10$.

\emph{Pre-registered hypotheses.} H1 repeats the ZTF detection rule. H2, the primary test, asks whether the edge-on
fraction among detected cases exceeds that expected from the $\sin i$ detection bias alone (one-sided parametric
bootstrap, $p<0.05$). H3 asks whether the observed minus expected excess is larger for deep eclipses
($>$\depEdgeB\,mag) than for shallow ones ($<$\depEdgeA\,mag), with a 95\% interval above zero.

\emph{Detection-bias model.} I injected Eq.~(\ref{eq:ltte}) with amplitude $sA_\mathrm{min}$ ($s=0.1$--$1.0$, ten
values, two random periastron times each) and the assigned orbit into the timings of every measurable control
(\tsInjN{} trials), and scored each trial with the same tests. The detection probability was modelled by a logistic
regression on $s$, $x=\ln(A_\mathrm{min}/\sigma_\mathrm{med})$ and their product, where $\sigma_\mathrm{med}$ is the
median timing error. For each detected case the expected edge-on fraction weights the inclinations of the
\nPairs{} matched controls of Sect.~\ref{sec:sample} by $P(\mathrm{detect}\mid s=|\sin i|,x)$. Intervals and $p$
values come from 1000 bootstrap replicates that resample the controls, the reference inclinations and the cases.
The protocol injected the delay into the light curves; to save computing time I injected it into the measured
time points instead (deviation D1, logged before any timing). On 30 controls the two methods agreed to a median
\tsDOneDK\% in recovered amplitude and in \tsDOneAgree{} of \tsDOneN{} detection outcomes, inside the limits fixed in
advance. The controls were timed and the bias model was frozen with file hashes before any case was timed; the
cases were then timed and tested once.

\subsection{Alignment model}\label{sec:model}

With the inner orbit at $i_\mathrm{in}=90^\circ$, an outer orbit at mutual inclination $\phi$ and relative node
$\Omega$ has $\cos i_\mathrm{out}=\sin\phi\cos\Omega$. A fraction $f$ of systems was taken to be aligned, with
$\phi$ drawn from a Rayleigh distribution of width $\sigma$ and $\Omega$ uniform, and the rest isotropic. Each
simulated inclination received a Gaussian error drawn from the observed \textit{Gaia} errors. Instrumental and
selection effects common to both samples were absorbed by a per-bin correction equal to the ratio of the control
histogram to an isotropic one. I fitted $f$ and $\sigma$ to the case histogram of $|\cos i|$ (nine bins) by
multinomial likelihood on a grid, with 200 bootstrap resamples of pairs. Because $f$ and $\sigma$ are degenerate,
I report the better-constrained fraction with $\phi<20^\circ$, $F_{20}$.

\subsection{Post hoc tests of the depth trend}\label{sec:posthoc}

After the first version of this paper was public, I ran one more set of tests. The plan and the code were frozen by
hash before these tests were run, but the earlier results were known, so all of them are post hoc. They use the
locked pairs and 4,000 bootstrap draws over pairs.

(i) I compared the excess of short and long eclipses at the same large trimmed amplitude (above \depEdgeB\,mag), split
at a duration of \durEdgeB{} in phase. (ii) I computed the excess of the deepest tertile for $G<12.5$ and $G>13.5$,
because the \textit{Gaia} observing mode changes near $G=13$. (iii) I computed the excess in three ranges of
$P_\mathrm{in}$ and in six cells of duration and depth. (iv) I fitted linear models of the paired difference on
standardised covariates: depth, $\ln P_\mathrm{in}$ and duration together, and depth and $\ln P_\mathrm{out}$
together. (v) I fitted a logistic model of the edge-on indicator of the cases on eclipse depth and on the fraction of
dimmed observations $f_\mathrm{dim}$ (Sect.~\ref{sec:artefact}). (vi) I computed the largest depth trend that the inner
inclination alone can make in the best-fitting mixture, with all deep systems at $i_\mathrm{in}=90^\circ$ and all
shallow ones at $75^\circ$ or $60^\circ$. (vii) I regressed the paired difference on the
case-minus-control differences of eleven covariates, leaving out $\sigma_i$: $G$, absolute $G$, colour, $\ln\varpi$,
$\ln P_\mathrm{out}$, the logarithms of the orbit significance and of the number of along-scan observations, \texttt{gof},
$\ln(\varpi/\sigma_\varpi)$, $\ln a_0$ and $e$. (viii) I extended the TESS injections to $s=3$ and recomputed the expected edge-on
fraction with $K=\alpha A_\mathrm{min}\sin i$ for $\alpha=1$, 1.5, 2 and 3, because the true amplitude can exceed
$K_\mathrm{min}$.

\subsection{Validation of the analysis}\label{sec:valid}

The analysis code was written with an AI assistant (see Acknowledgments), so I list how it was checked. Signal
recovery was calibrated with injections into negative controls. False detections were measured on matched controls.
Every number taken from the analysis is written into the text by a script that reads the result files. Every
reference with a DOI was checked against its DOI record.

\section{Results}\label{sec:results}

\subsection{Outer orbits of eclipsing systems are more often edge-on}\label{sec:excess}

\begin{figure*}[!t]
\centering
\includegraphics[width=180mm]{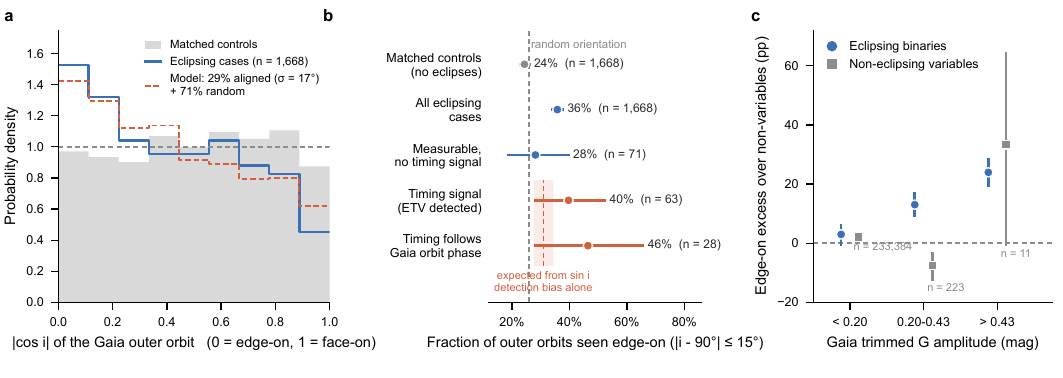}
\caption{Outer orbits of eclipsing binaries are more often edge-on than those of matched controls, and the excess
grows with eclipse amplitude.
(a) Distribution of $|\cos i|$ of the \textit{Gaia} DR4 outer orbit for \nPairs{} eclipsing systems (blue) and
their matched non-eclipsing controls (grey), with the best-fitting mixture of aligned and isotropic orbits (red
dashed; Sect.~\ref{sec:model}), which fits poorly (Sect.~\ref{sec:mixture}). The dashed line marks isotropy.
(b) Fraction of nearly edge-on outer orbits ($|i-90^\circ|\le15^\circ$) with exact 95\% binomial intervals, for the
controls, all eclipsing cases, ZTF-measurable cases without a timing signal, cases with a timing signal at the
\textit{Gaia} period, and cases whose timing also follows the \textit{Gaia} orbital phase. The red band is the
fraction expected among timing-detected systems from the $\sin i$ detection bias alone (median and 95\% interval).
(c) Edge-on excess over \vimNV{} non-variable orbits against the \textit{Gaia} trimmed $G$ amplitude, with the
same photometric measure and the same estimator for both groups: covariate-adjusted average marginal difference,
without adjustment for $\sigma_i$ (post hoc; blue: eclipsing cases, \ampOneN, \ampTwoN{} and \ampThreeN{} per bin;
grey: non-eclipsing variables, with the number of sources). Intervals are 95\%
bootstrap.}
\label{fig:align}
\end{figure*}

Of the \nPairs{} matched pairs, \caseAllPct\% of cases and \ctrlAllPct\% of controls have nearly edge-on outer
orbits, a paired excess of $\excAll$ percentage points (\excAllLo--\excAllHi; \caseOnly{} case-only against
\ctrlOnly{} control-only events, exact $p=\pExcess$). The control fraction is close to the isotropic value of
\isoPct\%. The excess is positive in both hemispheres ($\excNorth$ and $\excSouth$ points), for outer periods below
700\,d ($\excShort$) and above ($\excLong$), and when both inclination errors are below $10^\circ$ ($\excPrecise$).
The whole distribution of $|\cos i|$ shifts towards edge-on (Fig.~\ref{fig:align}a). Adjusting for $\ln a_0$, $e$,
$\sigma_i$ and $\ln P_\mathrm{out}$ leaves $\adjExc$ points (\adjLo--\adjHi), and pairs whose inclination errors
differ by less than $2^\circ$ ($n=\calN$) give $\calExc$ points (\calLo--\calHi). Against all \vimNV{} non-variable orbits, without matching, the edge-on fraction is \rateNV\%, against
\rateCase\% for cases. With the matching variables as covariates the adjusted excess is $\effMatch$ points; adding
$\sigma_i$ lowers it to $\vimEB$ (\vimEBLo--\vimEBHi). The whole drop comes from $\sigma_i$: cases have smaller
inclination errors than non-variable orbits (standardised mean difference \smdCaseNV). But $\sigma_i$ follows
the inclination itself, as expected when $i$ is derived from the Thiele--Innes elements: the error is small near
edge-on and large near face-on. Among non-variable orbits the edge-on fraction is \sieLowNV\% in the half with smaller
$\sigma_i$ and \sieHighNV\% in the other half (post hoc). Adjusting for $\sigma_i$ therefore partly adjusts for the
outcome, and I take $\vimEB$ and $\effMatch$ points as the lower and upper ends of the excess.

\begin{figure*}[!t]
\centering
\includegraphics[width=180mm]{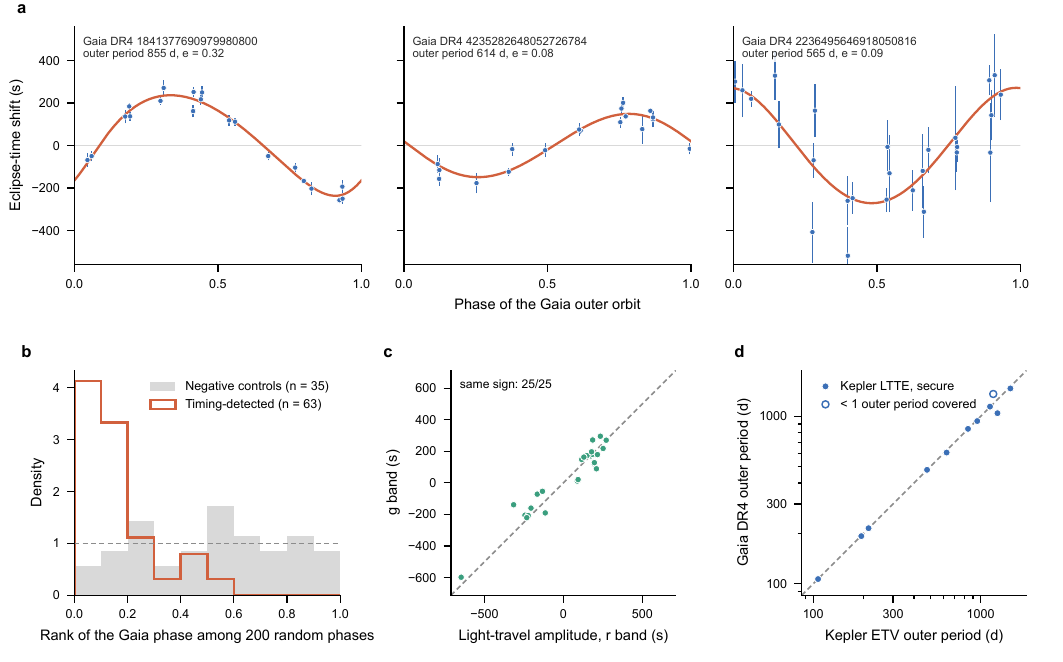}
\caption{ZTF eclipse times follow the \textit{Gaia} DR4 outer orbits.
(a) Eclipse-time shifts (blue, with $1\sigma$ errors, after removing a linear ephemeris) of three systems phase-matched
in both ZTF bands, against the phase of the \textit{Gaia} outer orbit. The red curve is Eq.~(\ref{eq:ltte}) with
the \textit{Gaia} $P_\mathrm{out}$, $e$, $\omega$ and periastron time; only its amplitude is fitted.
(b) Rank of the \textit{Gaia} phase among 200 random phases for the \phN{} systems with a timing signal (red) and
the \phCtrlN{} measurable negative controls (grey). A uniform distribution (dashed) is expected without signal.
(c) Fitted amplitude in the $g$ band against the $r$ band for the \signN{} systems phase-matched in $r$; the line
marks equality.
(d) \textit{Gaia} outer period against the outer period from \textit{Kepler} eclipse timing~\citep{Borkovits2016};
open symbol: less than one outer period covered.}
\label{fig:timing}
\end{figure*}

\subsection{The long orbits are tertiaries}\label{sec:tertiary}

Of \fullSelected{} new systems selected for the full timing study, \fullCases{} were measurable, against
\fullCtrlN{} negative controls. Eclipse times varied at the \textit{Gaia} period in \fullConf{} cases
(\fullFone\%) and \fullCtrlConf{} controls (\fullFzero\%; Fisher $p=\fullP$), meeting the pre-registered criterion.
Excluding outer periods near one-year aliases gave \sthreeCases{} against \sthreeCtrl{} ($p=\sthreeP$). Injected
signals of amplitude $A_\mathrm{min}$ were recovered in \injRec{} of \injN{} controls, at a median \injAmp{} of the
injected amplitude. The pilot had a higher detection rate (\pilotDet{} of \pilotMeas) than the full study
(\fullDet{} of \fullCases); its selection required $A_\mathrm{min}\ge200$\,s instead of 100\,s.

The timing variations follow the orbit that \textit{Gaia} measured, not only its period
(Fig.~\ref{fig:timing}a,b). In \phK{} of the \phN{} detected systems the \textit{Gaia} phase ranked in the top 10\%
of random phases ($p=\phP$), against \phCtrlK{} of \phCtrlN{} controls. The full study alone, without the pilot,
gives \fullPhK{} of \fullPhN{} (Fisher $p=\fullPhP$). Fixing the phase kept a median \phKeep{} of the free-phase
signal. Among the phase-matched systems the median ratio of fitted amplitude to $K_\mathrm{min}$ was \kRatio{}
(95\% bootstrap interval of the median \kRatioLo--\kRatioHi). Because the timing method recovers about \injAmp{} of
an injected amplitude, the true ratio is probably higher, as expected when the tertiary contributes light.

Three independent checks agree (Fig.~\ref{fig:timing}c,d):
\begin{itemize}
\item In the $g$ band, measurable for \gN{} of the \phN{} detected systems and \gCtrlN{} of the controls, the phase
match was reproduced in \gK{} systems ($p=\gP$) and \gCtrlK{} controls.
\item In the \signN{} systems phase-matched in $r$ with a measurable $g$ band, the $g$-band amplitude had the same
sign in \signK{} cases, with median ratio \kgkr{} (\kgkrLo--\kgkrHi), as a light-travel-time effect requires.
\item \kepAgree{} of the \kepN{} systems that are also \textit{Kepler} triples with secure light-travel-time
solutions~\citep{Borkovits2016} have a \textit{Gaia} period within 10\% of the \textit{Kepler} one.
\end{itemize}
A per-system false-discovery-rate test~\citep{Benjamini1995}, also pre-registered, confirmed no individual
system. Random periastron shifts close to the true one reproduce the signal, so the phase rank rarely reaches zero
(one of \phN{} systems), and per-system $p$-values stay above the threshold. As a post hoc substitute,
Table~\ref{tab:confirmed} lists the 13 systems phase-matched in both bands. No detected system has a phase rank
above \rankMax, against about \rankExp{} expected if false detections had random phases.

\begin{table*}[!t]
\caption{The 13 timing-detected systems whose eclipse times follow the \textit{Gaia} DR4 orbital phase in both the
ZTF $r$ and $g$ bands (phase rank $\le0.10$ in each; post hoc list). $K_\mathrm{min}=(a_0/\varpi)\sin i\times499$\,s;
$K_r$ and $K_g$ are the fitted light-travel amplitudes with free sign. $P_\mathrm{in}$ and depth are the period
and primary eclipse depth of the \textit{Gaia} eclipsing-binary model; $i$ is the outer-orbit inclination with its
$1\sigma$ error.}
\label{tab:confirmed}
\centering
\small
\setlength{\tabcolsep}{6pt}
\begin{tabular}{@{}lrrrrrrrrr@{}}
\toprule
\textit{Gaia} DR4 source\_id & $G$ & $P_\mathrm{in}$ (d) & Depth & $P_\mathrm{out}$ (d) & $e$ & $i$ ($^\circ$) & $K_\mathrm{min}$ (s) & $K_r$ (s) & $K_g$ (s) \\
 & (mag) & & (mag) & & & & & & \\
\midrule
252807586137056128 & 14.9 & 0.228 & 0.84 & 438 & 0.06 & $76\pm2$ & 116 & $116$ & $148$ \\
967860301651171200 & 15.2 & 0.299 & 0.49 & 494 & 0.28 & $72\pm2$ & 213 & $234$ & $295$ \\
2236495646918050816 & 13.9 & 0.534 & 0.30 & 565 & 0.09 & $111\pm1$ & 297 & $271$ & $270$ \\
4235282648052726784 & 14.0 & 0.415 & 0.73 & 614 & 0.08 & $89\pm3$ & 190 & $149$ & $172$ \\
2164824393789093504 & 15.0 & 0.326 & 0.60 & 775 & 0.17 & $133\pm2$ & 187 & $184$ & $180$ \\
4603295374616757760 & 15.0 & 1.008 & 0.72 & 793 & 0.51 & $75\pm2$ & 173 & $179$ & $197$ \\
4494244608783122176 & 15.3 & 0.265 & 0.41 & 818 & 0.52 & $68\pm4$ & 198 & $216$ & $179$ \\
1841377690979980800 & 14.7 & 0.279 & 0.77 & 855 & 0.32 & $92\pm2$ & 228 & $-244$ & $-205$ \\
4313680335408776576 & 13.7 & 0.368 & 0.53 & 888 & 0.41 & $78\pm2$ & 189 & $-205$ & $-160$ \\
2122755086032255616 & 14.5 & 0.519 & 0.73 & 898 & 0.42 & $59\pm4$ & 136 & $130$ & $163$ \\
1900571548730775296 & 15.0 & 0.235 & 0.72 & 916 & 0.44 & $84\pm2$ & 193 & $-232$ & $-221$ \\
2026359149309709184 & 15.5 & 0.258 & 0.33 & 924 & 0.80 & $80\pm3$ & 337 & $-648$ & $-598$ \\
3021985929165542656 & 15.6 & 0.756 & 0.43 & 1000 & 0.17 & $89\pm3$ & 219 & $196$ & $128$ \\
\bottomrule
\end{tabular}

\end{table*}

\subsection{Edge-on orbits among timing-detected triples}\label{sec:tsubset}

Systems with a timing signal are edge-on in \tK{} of \tN{} cases (\tPct\%), above the control rate (exact
$p=\tP$), which passed the first pre-registered rule. But that rule ignored that detection depends on
$\sin i$. The injections give detection probabilities rising from about 5\% at $s=0.1$ to about 70\% at $s=1$.
Weighting the control inclinations by them, the edge-on fraction expected among detected systems without any
alignment is \ET\% (\ETlo--\EThi\%). Against this expectation the observed fraction is not significant
($p=\rOneP$; $p=\rOnePhi$ at the upper end), and the revised pre-registered test fails. The phase-matched subset
(\mPct\%, \mK{} of \mN) is likewise not significant against its own expectation, computed with the phase-match probabilities,
which agrees with the detection value to 0.1 point (\EM\%; $p=\rOneMP$). A second
pre-registered test, with the expectation computed separately for the pilot and the full study, gave inconsistent
results ($p=\pilP$ and $p=\fullDPnew$), which by the pre-registered rule is weak evidence. Measurable systems without a timing
signal are also edge-on more often than expected (\nnK{} of \nnN, \nnPct\% against \EN\%), so the excess is not
confined to the detected subset. With only \tN{} detections, the ZTF subset shows that the orbits are tertiaries
but cannot test whether the excess survives among them; the TESS study below does.

\subsection{TESS timing: the excess persists among confirmed tertiaries}\label{sec:tessres}

\begin{figure}[!t]
\centering
\includegraphics[width=\columnwidth]{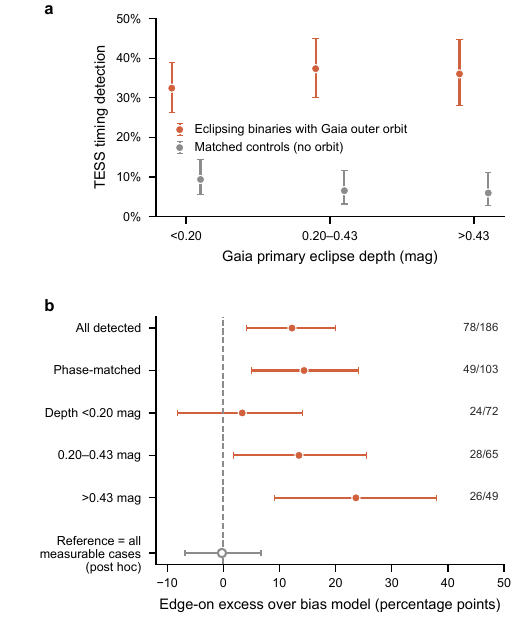}
\caption{TESS eclipse timing confirms the outer orbits, and the timing-detected tertiaries are more often edge-on than the
detection bias predicts. (a) Fraction of measurable systems with a timing signal at the \textit{Gaia} outer period,
for cases (\tsMeasCases) and matched controls (\tsMeasCtrls), by \textit{Gaia} primary eclipse depth; bars are 95\%
Clopper--Pearson intervals. (b) Edge-on excess ($|i-90^\circ|\le15^\circ$) of detected cases over the expectation from
the injection-calibrated $\sin i$ detection bias, for all detected and phase-matched systems and by depth; bars are
95\% bootstrap intervals, numbers give edge-on/total. The open symbol (post hoc) uses the inclinations of all
measurable cases as the reference.}\label{fig:tess}
\end{figure}

Of the \tsCases{} TESS cases and \tsCtrls{} controls, \tsDataCases{} and \tsDataCtrls{} had TESS light curves and
\tsMeasCases{} and \tsMeasCtrls{} were measurable. Timing signals at the \textit{Gaia} outer period were detected in
\tsDetCases{} cases (\tsDetCasesPct\%) and \tsDetCtrls{} controls (\tsDetCtrlsPct\%; Fisher $p=\tsHOneP$), so H1
passed, in every depth bin (Fig.~\ref{fig:tess}a). For the \tsPmN{} phase-matched systems, the fitted amplitude has
a median of \tsKratio{} times $K_\mathrm{min}$, as expected for real tertiaries whose light shrinks the photocentre
orbit.

Detected cases are edge-on in \tsEdgeK{} of \tsDetCases{} (\tsEdgeObs\%), against \tsEdgeExp\% expected from the
$\sin i$ detection bias, an excess of \tsExc{} points (95\% interval \tsExcLo--\tsExcHi; $p=\tsHTwoP$), so H2 passed
(Fig.~\ref{fig:tess}b). The phase-matched systems give \tsPmK{} of \tsPmN{} (\tsPmObs\%) against \tsPmExp\%, an excess of
\tsPmExc{} points (\tsPmExcLo--\tsPmExcHi). The excess is \tsShExc{} points (\tsShLo{} to \tsShHi) for eclipses
shallower than \depEdgeA\,mag, \tsMdExc{} (\tsMdLo--\tsMdHi) between \depEdgeA{} and \depEdgeB\,mag and \tsDpExc{}
(\tsDpLo--\tsDpHi) above \depEdgeB\,mag. The deep minus shallow difference is \tsDiff{} points
(\tsDiffLo--\tsDiffHi), so H3 passed. Recovery of injected signals is low, \tsRecA\%, \tsRecB\% and \tsRecC\% at
$s=0.1$, 0.5 and 1.0, which the bias model includes.

Because these systems show eclipse-time variations at the \textit{Gaia} period, they are tertiaries and not blends,
apart from false detections at about the control rate (\tsDetCtrlsPct\%); the phase-matched systems, whose timing
also follows the \textit{Gaia} orbital phase, give the same result. An edge-on excess among them beyond the
detection bias therefore cannot come from blended or spurious astrometric orbits.

\emph{Post hoc checks.} I ran further checks after the pre-registered results were known. Restricting the
reference to the matched controls of the TESS cases (Sect.~\ref{sec:sample}), which share their sky region and
brightness, leaves the excess unchanged: \tsRefAll{} points (\tsRefAllLo--\tsRefAllHi) for all \tsCases{} cases and
\tsRefMeas{} points (\tsRefMeasLo--\tsRefMeasHi) for the \tsMeasCases{} measurable ones. All \tsSubN{} subsamples (sky
side, brightness, outer period, number of sectors, cadence) have positive excesses, from \tsSubMin{} to \tsSubMax{}
points. Inclination enters no selection, measurability or detection step. The result also holds if the true amplitude exceeds
$K_\mathrm{min}$. With $\alpha=1$, 1.5, 2 and 3 (Sect.~\ref{sec:posthoc}) the excess is $\rvTA$ (\rvTACI), $\rvTB$ (\rvTBCI),
$\rvTC$ (\rvTCCI) and $\rvTD$ points (\rvTDCI). These values use one detection model, linear in $s$, for the whole
range up to $s=3$. It is only approximate: it gives \rvModLow\% at $s=0.2$ and \rvModThree\% at $s=3$, where \rvInjLow\% and
\rvInjThree\% of the injected signals were detected. Its slope at small $s$ is too flat, which lowers the expected edge-on
fraction. This is why $\alpha=1$ gives $\rvTA$ here but \tsExc{} in the pre-registered test. A model whose slope can change
at $s=1$ gives $\rvHinA$ (\rvHinACI) at $\alpha=1$, and a model in $\ln s$ gives $\rvLogA$ (\rvLogACI). For larger $\alpha$
these two models give $\rvAltMin$ to $\rvAltMax$ points, and every interval excludes zero.

Three checks test the detection step itself rather than alignment. Within the measurable cases, edge-on orbits are
more often detected at equal $x$ (odds ratio \tsCFourOR; coefficient \tsCFour, 95\% interval
\tsCFourLo--\tsCFourHi), and detected cases have a larger excess than random subsets of the measurable cases
(permutation $p=\tsPermP$). Both are expected from the $\sin i$ dependence of $K$ at fixed $A_\mathrm{min}$ and
confirm that the detection bias is real. When the inclinations of all measurable cases, instead of the matched
controls, are weighted with the same bias model, the predicted fraction among detected cases is \tsCFiveExp\%,
equal to the observed one (difference \tsCFive{} points, \tsCFiveLo{} to \tsCFiveHi). The bias model therefore
accounts fully for the selection by timing detection, and detection adds nothing beyond $\sin i$. Consistently,
measurable cases without a timing signal are also edge-on more often than expected (\tsNdK{} of \tsNdN, \tsNdObs\%
against \tsNdExp\%), as in ZTF. The excess is a property of the whole case sample; what TESS adds is that it is
present among systems confirmed as tertiaries.

\subsection{The excess grows with eclipse depth}\label{sec:depth}

The paired excess is $\depOne$ points (\depOneLo{} to \depOneHi) for primary eclipse depths below \depEdgeA\,mag,
$\depTwo$ (\depTwoLo--\depTwoHi) between \depEdgeA{} and \depEdgeB\,mag, and $\depThree$ (\depThreeLo--\depThreeHi)
above. The deep-minus-shallow difference, $\depDiff$ points (\depDiffLo--\depDiffHi), failed the pre-registered
criterion for a depth-independent excess. In eclipse duration the trend runs the other way: $\durOne$ points
(\durOneLo--\durOneHi) for the shortest eclipses and none (\durThreeLo{} to \durThreeHi) for durations of
\durEdgeB--0.40 in phase, typical of contact and near-contact systems. The trend is also present among the systems
measurable with ZTF timing: their edge-on fraction is \timOnePct\%, \timTwoPct\% and \timThreePct\% in the three
depth tertiles ($n=\timOneN$, \timTwoN{} and \timThreeN), and timing detections concentrate in deep eclipses
(\timOneDet, \timTwoDet{} and \timThreeDet).

The eclipse depth of a binary and the amplitude of a non-eclipsing variable are different measures. I therefore
compared the two groups on one measure, the \textit{Gaia} trimmed $G$ amplitude (\texttt{trimmed\_range\_mag\_g\_fov}),
which exists for all \nPairs{} cases and correlates with the eclipse depth ($r=\ampCorr$). Binned by the case
amplitude, the paired excess is $\ampOne$ points (\ampOneLo{} to \ampOneHi) below \depEdgeA\,mag, $\ampTwo$
(\ampTwoLo--\ampTwoHi) between \depEdgeA{} and \depEdgeB\,mag, and $\ampThree$ (\ampThreeLo--\ampThreeHi) above
(Fig.~\ref{fig:align}c shows the same pattern against non-variable orbits).

To compare the two groups with one estimator, I fitted one logistic model to eclipsing cases, non-eclipsing
variables and \vimNV{} non-variable orbits. Because $\sigma_i$ tracks the outcome (Sect.~\ref{sec:excess}), I
show the model without $\sigma_i$ (post hoc) and keep the pre-registered model with $\sigma_i$ as a conservative
check. Without $\sigma_i$, eclipsing cases differ from non-variable orbits by $\nsEOne$, $\nsETwo$ and $\nsEThree$
points in the three amplitude bins, and non-eclipsing variables by $\nsVOne$ (\nsVOneLo--\nsVOneHi), $\nsVTwo$
(\nsVTwoLo{} to \nsVTwoHi) and $\nsVThree$ points (Fig.~\ref{fig:align}c). At equal amplitude, eclipsing binaries
exceed the variables by $\nsDTwo$ points (\nsDTwoLo--\nsDTwoHi) in the middle bin and not below \depEdgeA\,mag
($\nsDOne$, \nsDOneLo{} to \nsDOneHi). With $\sigma_i$ in the model the middle-bin difference is smaller but still
positive, $\eqvTwo$ points (\eqvTwoLo--\eqvTwoHi; pre-registered). The pre-registered primary test for all
variables above \depEdgeA\,mag ($n=\vimPrimN$) gives $\vimPrim$ points (\vimPrimLo{} to \vimPrimHi) and rejects a
general variability bias.

Above \depEdgeB\,mag the check fails for lack of stars. Only \vimAthreeN{} non-eclipsing variables are that
variable: three young stellar objects, three long-period variables, three Cepheids, one $\delta$~Scuti star and one
unclassified source, most of them bright. Six of them are edge-on ($\nsVThree$ points without $\sigma_i$, \nsVThreeLo{} to \nsVThreeHi;
$\vimAthree$ with it). They are genuine non-eclipsing variables, so an astrometric bias at large amplitude is
not excluded for the deepest bin. A sharper test, eclipses deeper than \depEdgeB\,mag in sources with trimmed
amplitude below \depEdgeA\,mag, had only \decN{} pairs and was not informative.

\subsection{Checks for instrumental signatures}\label{sec:artefact}

An astrometric artefact that mimics edge-on orbits should be strongest in poorly constrained or poorly fitted
orbits, or depend on the scanning law. I split the deepest tertile by $\sigma_i$, by \texttt{gof} and by
$|\beta|$, the ecliptic latitude, with a pre-registered rule that flags any split whose difference excludes zero.
The excess was larger in the half with smaller $\sigma_i$ ($\splSieLow$ against $\splSieHigh$ points; difference
$\splSieD$, \splSieDLo{} to \splSieDHi) and in the better-fitting half ($\splGofLow$ against $\splGofHigh$;
$\splGofD$, \splGofDLo{} to \splGofDHi), and did not differ with $|\beta|$ ($\splLatD$, \splLatDLo{} to
\splLatDHi). The flag was therefore triggered. RUWE was not used: it is not available for these sources in the extract used here,
and as a residual against a single-star model it is inflated by a real orbit, whereas \texttt{gof} tests the
orbital fit itself.

Two post hoc facts qualify the flag. The $\sigma_i$ split is confounded with the outcome, because $\sigma_i$ follows
the inclination in all orbits (Sect.~\ref{sec:excess}). The \texttt{gof} split is not: among non-variable orbits
the edge-on fraction is \gofLowNV\% and \gofHighNV\% in its two halves. The excess is thus larger in better-fitted
orbits, the opposite of what a fitting artefact would produce. Nor do the edge-on outer orbits of deep-eclipse
cases prefer a node orientation relative to the local direction of ecliptic north (Rayleigh test on $2\Omega$, $p=\omP$, $n=\omN$; controls
$p=\omPctrl$).

\emph{Observations taken during eclipse} (post hoc, plan frozen before the data were retrieved). If the dimming
during eclipses perturbed the astrometric solution, the excess should grow with the fraction of \textit{Gaia}
observations taken while the source was dimmed. From the DR4 epoch photometry of each case I counted the
field-of-view transits at least 0.2\,mag fainter than the median, $f_\mathrm{dim}$, and split the \ieDN{}
deepest-tertile pairs at the median of $f_\mathrm{dim}$. The paired excess is \ieDExcLow{} points
(\ieDExcLowLo--\ieDExcLowHi) in the half with fewer dimmed observations (mean $f_\mathrm{dim}=\ieDFLo\%$) and
\ieDExcHigh{} points (\ieDExcHighLo--\ieDExcHighHi) in the other half (\ieDFHi\%), a difference of \ieDDiff{} points
(\ieDDiffLo{} to \ieDDiffHi). By the rule fixed in advance, this disfavours an artefact from observations taken
during eclipse. In the middle tertile, where dimmed observations are rarer, the difference is \ieMDiff{} points
(\ieMDiffLo--\ieMDiffHi; descriptive).

\subsection{Post hoc tests of the depth trend}\label{sec:phres}

Table~\ref{tab:posthoc} lists the excess in the subsamples of Sect.~\ref{sec:posthoc}.

\emph{Amplitude and eclipse shape.} Above \depEdgeB\,mag, systems with short eclipses have an excess of $\rvAmpShort$ points
and systems with long eclipses, typical of contact binaries, have $\rvAmpLong$. The difference is $\rvAmpDiff$ points
(\rvAmpDiffCI), so an effect of eclipse shape at equal amplitude is not shown. This test does not separate alignment from an
amplitude artefact.

\emph{Brightness.} In the deepest tertile the excess is present on both sides of $G=13$.

\emph{Depth, period and duration.} The excess grows with depth for short and for long eclipses. Shallow long eclipses
have fewer edge-on orbits than their controls ($\rvLA$ points, \rvLACI), and this cancels the excess of the deeper long eclipses in the group values of
 Sect.~\ref{sec:depth}. In the joint model only the depth term has an interval that excludes zero: $\rvJDepth$ points per standard deviation
(\rvJDepthCI), against $\rvJPin$ (\rvJPinCI) for $\ln P_\mathrm{in}$ and $\rvJDur$ (\rvJDurCI) for duration.

\emph{Outer period.} The excess falls with outer period, by $\rvPout$ points per standard deviation of $\ln P_\mathrm{out}$
(\rvPoutCI) at fixed depth.

\emph{Dimmed observations.} Among all cases, the edge-on fraction depends on depth ($\rvFdAllDep$ in log-odds per standard
deviation, \rvFdAllDepCI), but a dependence on $f_\mathrm{dim}$ at fixed depth is not shown ($\rvFdAll$, \rvFdAllCI). The same
holds for $f_\mathrm{dim}$ in the middle tertile ($\rvFdMid$, \rvFdMidCI). The two covariates are correlated
($r=\rvCorrAll$ and \rvCorrMid), so this test has limited power.

\emph{Inner inclination.} If all shallow systems had $i_\mathrm{in}=75^\circ$ and all deep ones $90^\circ$, the best-fitting
mixture would give a deep minus shallow difference of \rvGeoA{} points, and \rvGeoB{} points for $60^\circ$. The observed
difference is $\depDiff$. Inner inclination alone is therefore not enough to make the trend.

\emph{Covariates.} The adjustment without $\sigma_i$ gives an excess of $\rvNoSig$ points (\rvNoSigCI), close to the
unadjusted $\excAll$.

\begin{table}[!t]
\caption{Post hoc subsamples: paired excess of nearly edge-on outer orbits, in percentage points. Depth classes are the
tertiles of Sect.~\ref{sec:depth}; duration is the primary eclipse duration in phase.}
\label{tab:posthoc}
\centering
\small
\begin{tabular}{@{}l@{\hspace{16pt}}r@{\hspace{20pt}}l@{}}
\toprule
Subsample & Pairs & Excess (95\% interval) \\
\midrule
\multicolumn{3}{@{}l}{\textit{Trimmed amplitude above \depEdgeB\,mag}} \\
\quad duration below \durEdgeB & \rvAmpShortN & $\rvAmpShort$ (\rvAmpShortCI) \\
\quad duration \durEdgeB{} or more & \rvAmpLongN & $\rvAmpLong$ (\rvAmpLongCI) \\
\multicolumn{3}{@{}l}{\textit{Deepest depth tertile}} \\
\quad $G<12.5$ & \rvBrightN & $\rvBright$ (\rvBrightCI) \\
\quad $G>13.5$ & \rvFaintN & $\rvFaint$ (\rvFaintCI) \\
\multicolumn{3}{@{}l}{\textit{Inner period}} \\
\quad below 0.5\,d & \rvPinAN & $\rvPinA$ (\rvPinACI) \\
\quad 0.5--1.5\,d & \rvPinBN & $\rvPinB$ (\rvPinBCI) \\
\quad 1.5--10\,d & \rvPinCN & $\rvPinC$ (\rvPinCCI) \\
\multicolumn{3}{@{}l}{\textit{Duration below \durEdgeB}} \\
\quad shallow & \rvSAN & $\rvSA$ (\rvSACI) \\
\quad middle depth & \rvSBN & $\rvSB$ (\rvSBCI) \\
\quad deep & \rvSCN & $\rvSC$ (\rvSCCI) \\
\multicolumn{3}{@{}l}{\textit{Duration \durEdgeB{} or more}} \\
\quad shallow & \rvLAN & $\rvLA$ (\rvLACI) \\
\quad middle depth & \rvLBN & $\rvLB$ (\rvLBCI) \\
\quad deep & \rvLCN & $\rvLC$ (\rvLCCI) \\
\bottomrule
\end{tabular}

\end{table}

\subsection{The fraction of nearly coplanar systems}\label{sec:mixture}

Read as alignment, the mixture model gives $f=\fAlAll$ (\fAllLo--\fAllHi) aligned systems with
$\sigma=\sigAll^\circ$, and a fraction with mutual inclination below $20^\circ$ of $F_{20}=\FtwAll\%$
(\FtwAllLo--\FtwAllHi\%). A uniform spherical cap gives \FcapPct\% (\FcapLo--\FcapHi\%), and the \nPrec{} pairs with
both inclination errors below $10^\circ$ give \FprecPct\% (\FprecLo--\FprecHi\%). $F_{20}$ is \FtwShort\% below
700\,d and \FtwLong\% above, a difference (below minus above) of $\Fdiff$ points (\FdiffLo{} to \FdiffHi; the interval is lopsided because the
bootstrap distribution of $F_{20}$ is skewed). The paired excess is larger
below 700\,d ($\excShort$ against $\excLong$ points), but the two fits differ in width ($\sigma=\sigShort^\circ$
against $\sigLong^\circ$), so $F_{20}$, the mass within $20^\circ$, does not follow the excess. Blends change $F_{20}$ in a way
that depends on their orbits. If a fraction $b$ of the orbits were blends with isotropic orbits, they would only
dilute the signal, and the fraction among real triples would be $F_{20}/(1-b)$: \FtwBlendA\% for $b=0.15$ and
\FtwBlendB\% for $b=0.38$, the largest blend fraction allowed by the timing study. If instead blends were
preferentially edge-on, they would add to the excess, and $F_{20}$ would overstate alignment.

No model describes the data well. A refit of the mixture with independent simulations ($F_{20}=\FtwRefit\%$) gives
$\chi^2=\gofChi$ over nine bins (6 degrees of freedom), worse than all \gofBoot{} parametric bootstrap replicates. The largest residual is
a deficit of face-on orbits (\faceObs{} observed, \faceExp{} expected). In the second pre-registered round I let
the inner inclination vary ($75^\circ$--$90^\circ$ for detached and $60^\circ$--$90^\circ$ for contact-like inner
binaries). The mixture then gives $f=\mAlf$, $\sigma=\mAls^\circ$ and $F_{20}=\mAlF\%$, but still fails
($\chi^2=\mAlChi$, bootstrap $p=\mAlP$; \faceObs{} face-on orbits observed, \mAlFaceExp{} expected). A model in which
near-polar mutual inclinations ($50^\circ$--$130^\circ$) are partly depleted, as expected from von
Zeipel--Lidov--Kozai cycles with tidal friction~\citep{Fabrycky2007,Naoz2016,NaozFabrycky2014}, fits better
($\Delta\mathrm{AIC}=\polDAIC$ in the first round) but also fails narrowly ($F_{20}=\mPolF\%$, $\chi^2=\mPolChi$,
$p=\mPolP$). $F_{20}$ lies between \FtwRefit\% and \mAlF\% in every version of this mixture, but since none fits, I treat it as a descriptive number.

\section{Discussion}\label{sec:discussion}

\subsection{What the excess measures}

Four results constrain the interpretation.
\begin{itemize}
\item The edge-on excess does not depend on one subsample: it appears in both hemispheres and
period ranges and survives covariate adjustment, although its size ranges from $\vimEB$ to $\effMatch$ points
depending on whether the inclination error is adjusted for.
\item The orbits belong to tertiaries: eclipse times follow their period and phase in two bands, without the
pilot, and recover \textit{Kepler} periods. Among systems measurable with ZTF, the timing detection rate is
highest in the deepest tertile (\timThreeDet{} of \timThreeN, against \timOneDet{} of \timOneN{} in the shallowest),
which suggests that deep-eclipse systems are mostly physical triples. But deeper eclipses also give smaller timing errors.
\item On a common amplitude scale, eclipsing binaries of moderate amplitude are more often edge-on than
non-eclipsing variables of the same amplitude, which show at most a small excess ($\nsVOne$ points below
\depEdgeA\,mag). A general bias of the astrometry of variable
sources therefore does not explain the excess at amplitudes up to \depEdgeB\,mag.
\item The excess vanishes for shallow eclipses and grows with depth, on both the eclipse depth and the common
amplitude scale. In a joint model the trend goes with depth, and no separate trend with inner period or duration is shown (post hoc).
\end{itemize}
The ZTF timing subset could not settle the role of blends: once the $\sin i$ detection bias was included, its
edge-on fraction was consistent with no alignment. The TESS timing does: among \tsDetCases{} systems confirmed as
tertiaries by timing at the \textit{Gaia} period, the edge-on excess persists beyond the detection bias
(\tsExc{} points) and is largest for deep eclipses (Sect.~\ref{sec:tessres}). Blended or spurious orbits therefore do
not produce the excess. The TESS result does not separate the two readings below, because a deep eclipse could
perturb the astrometric solution of a real tertiary as well.

The depth dependence admits two readings. In the physical reading, deeper eclipses select inner orbits closer to
$90^\circ$, so an outer orbit aligned with the inner one is more often edge-on. Shallow eclipses also include blends, in
which the astrometric orbit may belong to a different star than the eclipsing pair. Both effects push the excess towards
deep eclipses. But the inner inclination alone gives at most \rvGeoB{} of the observed $\depDiff$ points
(Sect.~\ref{sec:phres}). The physical reading therefore needs more: blends among the shallow systems, or a real difference in
alignment between the two groups. I cannot separate these with the present data.

In the artefact reading, the large brightness changes of deep eclipses perturb the astrometric
solution~\citep{Halbwachs2023}. Four results argue against it: the comparison with variables of equal moderate amplitude,
the larger excess in better-fitted orbits, the absence of a preferred node orientation and, in the deepest bin, an excess
that does not grow with the fraction of observations taken during eclipse (post hoc). The first does not cover the
deepest bin, where there are only \vimAthreeN{} non-eclipsing variables, \vThreeEdge{} of them edge-on.
Eclipse shape does not help to decide. Contact-like systems show no excess as a group, but those with large amplitudes do
($\rvAmpLong$ points), as an amplitude artefact would also predict. I therefore regard the excess as consistent with partial
alignment of compact triples, without claiming that alignment is established.

\subsection{Comparison with other measurements}

If the excess is read as alignment, the fraction within $20^\circ$ in the simple models (about \FtwAll\%) is
similar to the \tokoPct\% found by~\citet{Tokovinin2026} for hierarchies with eclipsing inner pairs. That value
came from resolved outer orbits of wider systems; for a review of mutual inclinations in multiple stars
see~\citet{Tokovinin2021}. The excess falls with outer period (post hoc), in the same sense as the
stronger alignment of more compact triples in earlier studies~\citep{Tokovinin2017}. The DR4 analysis of two-Keplerian solutions favours mutual inclinations below
$60^\circ$ in compact systems~\citep{GaiaDR4bd2026}, \citet{Bashi2024} found statistical evidence of alignment
among DR3 astrometric triples, and \textit{Kepler} eclipse timing showed a peak near coplanarity with a misaligned
component~\citep{Rappaport2013,Borkovits2016}. Formation of close binaries through disc
fragmentation and migration~\citep{MoeKratter2018} would tend to leave compact triples aligned. The deficit of face-on orbits and the better fit of a
model with depleted near-polar configurations agree qualitatively with secular evolution under von
Zeipel--Lidov--Kozai cycles and tides~\citep{Fabrycky2007,NaozFabrycky2014,Naoz2016}, although neither model fits
the data. \citet{Doos2026} reported an edge-on excess in a high-mass-function subsample with TESS timing. This sample
covers all eclipsing systems with DR4 outer orbits and compares them with matched controls and with variable
stars. The timing results agree with the per-system confirmations of DR4 orbits in~\citet{Badul2026}
and~\citet{Taubenheim2026}. They add a population test against negative controls, an injection calibration and an
independent band.

\subsection{Limitations}

\begin{itemize}
\item The ZTF timing covers the northern sky and $13.5\le G\le18$; only \tN{} systems have a timing signal, too few to
overcome the detection bias, and its pilot and full-study tests disagree. The TESS timing has enough detections. But most of its light curves come from full-frame images, the recovery of injected signals is low (\tsRecC\% at
$s=1$), and the detection-bias model rests on injections at the timing level (deviation D1, validated on 30
controls).
\item The variability test has only \vimAthreeN{} non-eclipsing variables above \depEdgeB\,mag, so it does not
cover the deepest eclipses, where the excess is largest. A test that separates eclipse depth from photometric
amplitude had too few systems.
\item The post hoc tests were planned after the main results were known. The inner inclination alone does not explain the
depth trend, and the deficit of edge-on orbits among shallow contact-like systems ($\rvLA$ points) has no tested
explanation. Outer orbits perpendicular to an edge-on inner orbit would be nearly edge-on in \rvPolar\% of cases,
\rvPolarGap{} points below isotropy, so high mutual inclinations could give a deficit. Blends with randomly oriented orbits
would only dilute the excess, not reverse it.
\item The size of the excess depends on the reference population and on adjustment for $\sigma_i$, which itself
tracks inclination ($\vimEB$ to $\effMatch$ points).
\item The pre-registered artefact check was triggered. My reading of it (confounding of $\sigma_i$, direction of
the \texttt{gof} split) is post hoc.
\item The TESS result excludes blends as the source of the excess among timing-confirmed systems, but in the full
sample blends seen preferentially edge-on could still add to it.
\item No mixture model fits the inclination distribution, so $F_{20}$ is a descriptive summary, not a measured
fraction.
\item Most pre-registered analyses were specified in two further protocols after the primary analyses were complete. They were frozen before being run, but the choice of tests was informed by the earlier results.
\end{itemize}
Three measurements would help to decide: spectroscopic orbits of the TESS- and ZTF-confirmed systems, inner
inclinations from light-curve models, and a test for the deepest eclipses that controls the photometric amplitude.

\section{Conclusions}\label{sec:conclusions}

\begin{enumerate}
\item The \textit{Gaia} DR4 outer orbits of eclipsing binaries are edge-on more often than those of matched
controls ($\excAll$ points). Adjusted estimates range from $\vimEB$ to $\effMatch$ points.
\item ZTF eclipse timing shows that these orbits belong to tertiaries: the timing follows the \textit{Gaia}
period and phase in two bands and recovers \textit{Kepler} outer periods.
\item The excess is absent for shallow eclipses and largest for deep ones. At equal moderate
amplitude, eclipsing binaries exceed non-eclipsing variables by $\eqvTwo$ points (\eqvTwoLo--\eqvTwoHi; pre-registered),
and by $\nsDTwo$ points without adjustment for $\sigma_i$ (post hoc).
\item TESS eclipse timing, analysed with a separate pre-registered protocol, detects the outer orbit in
\tsDetCases{} of \tsMeasCases{} measurable systems (controls \tsDetCtrls{} of \tsMeasCtrls). Among these timing-detected
tertiaries the edge-on excess persists beyond the detection bias (\tsExc{} points, 95\% interval
\tsExcLo--\tsExcHi) and is largest for deep eclipses, so blended or spurious orbits do not explain it.
\item The excess is consistent with partial alignment of compact eclipsing triples, but a depth-dependent
selection or astrometric effect in the deepest eclipses is not excluded. An artefact from observations taken during eclipse is disfavoured. The inner inclination alone
does not explain the growth with depth.
\end{enumerate}
The 13 systems phase-matched in both bands (Table~\ref{tab:confirmed}) are targets for spectroscopic and
photodynamical follow-up, as are the \tsPmN{} brighter TESS phase-matched systems
(Appendix~\ref{app:tess}).

\section*{Data availability}
The analysis protocols (including the TESS protocol and its deviations), scripts, hashes, per-system timing
results, the TESS catalogue of Appendix~\ref{app:tess} and figure data are available on Zenodo
(\href{https://doi.org/10.5281/zenodo.25868058}{doi:10.5281/zenodo.25868058}).

\acknowledgments
\section*{Acknowledgments}
This work has made use of data from the European Space Agency (ESA) mission \textit{Gaia}
(\url{https://www.cosmos.esa.int/gaia}), processed by the \textit{Gaia} Data Processing and Analysis Consortium
(DPAC). Based on observations obtained with the Samuel Oschin 48-inch Telescope at the Palomar Observatory as part
of the Zwicky Transient Facility project, retrieved from the NASA/IPAC Infrared Science Archive. This paper includes data collected by the TESS
mission, funded by the NASA Science Mission Directorate, and obtained from the Mikulski Archive for Space
Telescopes (MAST) at the Space Telescope Science Institute. This research
used the VizieR catalogue access tool, CDS, Strasbourg.

\textit{Use of generative AI.} Generative AI tools were used to assist with the analysis, literature search, and
drafting and editing of the text. The author takes full responsibility for the content.

\FloatBarrier
\bibliographystyle{aa}
\bibliography{refs}

\onecolumngrid
\clearpage
\begin{appendix}
\section{TESS timing-detected tertiaries}\label{app:tess}

The machine-readable catalogue of all \tsDetCases{} TESS timing-detected systems (\tsPmN{} phase-matched) gives the
\textit{Gaia} DR4 source\_id, position, $G$, $P_\mathrm{in}$, primary eclipse depth, $P_\mathrm{out}$, $e$,
$i_\mathrm{out}$, $A_\mathrm{min}$, the fitted light-travel amplitude $K$ (free sign), $|K|/K_\mathrm{min}$, the number
of sectors and time points, the median timing error, and the period and phase ranks. Table~\ref{tab:tesstop} lists
the 15 brightest phase-matched systems. About \tsDetCtrlsPct\% of period detections are expected to be false, as in
the controls.

\begin{center}
\tablehere
\caption{The 15 brightest TESS phase-matched systems (period rank $\le0.05$ and phase rank $\le0.10$; full list in
the machine-readable catalogue). $K_\mathrm{min}=(a_0/\varpi)\sin i\times499$\,s.}
\label{tab:tesstop}
\small
\setlength{\tabcolsep}{10pt}
\begin{tabular}{@{}lrrrrrrr@{}}
\toprule
\textit{Gaia} DR4 source\_id & $G$ & $P_\mathrm{in}$ & Depth & $P_\mathrm{out}$ & $i_\mathrm{out}$ & $K$ & $|K|/K_\mathrm{min}$ \\
 & (mag) & (d) & (mag) & (d) & ($^\circ$) & (s) & \\
\midrule
3851986847287294080 & 7.67 & 3.594 & 0.27 & 951 & 82 & 556 & 2.54 \\
5242924616129248896 & 9.63 & 0.728 & 0.20 & 486 & 65 & 125 & 0.99 \\
5725662825480027648 & 9.72 & 1.899 & 0.11 & 993 & 123 & $-$277 & 1.01 \\
1388973770484848256 & 9.99 & 1.998 & 0.06 & 592 & 102 & 144 & 0.97 \\
5311911239827886464 & 10.00 & 1.228 & 0.12 & 805 & 67 & 337 & 1.19 \\
5627090233664416896 & 10.01 & 2.568 & 0.51 & 347 & 94 & $-$174 & 0.98 \\
242480354453611648 & 10.04 & 1.841 & 0.30 & 1431 & 104 & 606 & 2.39 \\
6060928591106012032 & 10.05 & 1.068 & 0.25 & 1119 & 41 & 247 & 1.05 \\
2029046561868052992 & 10.06 & 2.141 & 0.14 & 588 & 98 & $-$234 & 0.87 \\
2102510053312028928 & 10.11 & 1.787 & 0.29 & 421 & 76 & 268 & 1.02 \\
1078200927766641280 & 10.13 & 2.510 & 0.16 & 1368 & 84 & 236 & 1.05 \\
3357942737827210624 & 10.15 & 1.446 & 0.34 & 629 & 83 & $-$191 & 0.96 \\
462216172719383552 & 10.27 & 0.606 & 0.37 & 665 & 99 & 336 & 1.29 \\
5518732709908498560 & 10.41 & 0.390 & 0.71 & 1213 & 89 & 292 & 1.04 \\
3460522568491270784 & 10.43 & 1.280 & 0.05 & 283 & 104 & $-$320 & 2.62 \\
\bottomrule
\end{tabular}

\end{center}

\end{appendix}

\end{document}